\documentclass[aps,prl,reprint,amsmath,amssymb,showpacs,nobibnotes]{revtex4-1}
\usepackage{graphicx}
\usepackage{hyperref} 
\usepackage{dsfont}    
\usepackage{color}

\newcommand{\rrr}[1]{\vskip 0.2cm \noindent{\it #1} ---}

\begin{document}
\title{Holographic Casimir Energy: An Area Formula and O(N) Correspondence}
\author{Rong-Xin Miao}
\affiliation{School of Physics and Astronomy, Sun Yat-Sen University, Zhuhai, 519082, China}


\begin{abstract}
We find that, like entanglement and Rényi entropy, the Casimir energy can be derived from the area of a hypersurface in AdS/CFT. Furthermore, we prove that minimal-tension AdS/BCFT and the weak-coupling limit of the normal $O(N)$ model yield identical normalized log partition functions and asymptotically saturate several BCFT bounds. We conjecture a duality for $N=1$ (Ising), potentially extendable to $N>1$ by introducing brane scalars. As applications, we show the force between two distant spherical defects resembles the Casimir-Polder force between two atoms. In the minimal-tension limit, the holographic Casimir energy obeys strong subadditivity, implying attraction between star-shaped bodies even without reflection symmetry.
\end{abstract}

\maketitle


\rrr{Introduction} Defects play a crucial role in quantum field theory, providing a framework for studying generalized symmetries and various quantum phenomena. Topological defects encode generalized global symmetries through their fusion properties \cite{Gaiotto:2014kfa, Chang:2018iay}, while more general defects probe quantum correlations and vacuum fluctuations. The codim-2 replica twist defect encodes entanglement across an entangling surface, and codim-1 boundary/interface defects give rise to the Casimir effect \cite{Casimir:1948dh, Bordag:2009zz}. In this letter, we develop a unified description of entanglement entropy and the Casimir effect within AdS/CFT \cite{Maldacena:1997re} and offer insights into the gravity dual of the normal Ising and $O(N)$ models.

Quantum entanglement is fundamental to our modern understanding of gravity. The bipartite entanglement is described by entanglement entropy (EE) \( S_{\text{EE}}=-\text{Tr} \rho_A \ln \rho_A \), where $\rho_A=\text{Tr}_{\bar{A}}\rho$ is the reduced density matrix. In AdS/CFT,  EE can be calculated using the area of a codim-2 minimal surface, described by the Ryu-Takayanagi (RT) formula \cite{Ryu:2006bv}:
\begin{align}\label{RT}
S_{\text{EE}}=\frac{\text{Area(Minimal Surface}_2)}{4G_N},
\end{align} 
where $G_N$ is Newton's constant. It highlights a profound connection between gravity and quantum information. The Rényi entropy (RE) is a one-parameter generalization of EE, defined as \( S_{n} = \frac{1}{1-n} \ln \text{Tr} \, \rho_A^n \). It provides richer information about entanglement and reduces to EE as \( n \to 1 \). Dong proposes to calculate the holographic Rényi entropy by employing the area of a codim-2 cosmic brane \(n^2\partial_n (\frac{n-1}{n} S_n)=\text{Area(Cosmic Brane})/(4G_N)\) \cite{Dong:2016fnf}. See also early work of \cite{Hung:2011nu}. Because of the non-zero tension $T_C=(n-1)/(4n G_N)$, the cosmic brane back-reacts on the geometry by creating a conical deficit angle $\Delta \phi=2\pi (n-1)/n$. 
Dong's formula can be expressed in integral form as
\begin{align}\label{Dong}
S_n=\frac{1}{T_C}\int_0^{T_C} \frac{\text{Area(Cosmic Brane})}{4G_N} dT',
\end{align} 
which simplifies to the RT formula when \( T_C \to 0 \). 

Similar to Rényi entropy, we find that the Casimir free energy can be derived from the area of a codim-1 brane: 
\begin{align}\label{Casimir}
W|^{T}_{0}=\int_{0}^{T} \frac{\text{Area(Casimir Brane})_{\text{ren}}}{8\pi G_N} dT',
\end{align} 
where the area represents the volume of the codim-1 brane per unit Euclidean time. We refer to both the thin-shell brane in AdS/ICFT \cite{Bachas:2001vj} and the end-of-the-world (EOW) brane in AdS/BCFT \cite{Takayanagi:2011zk} as the Casimir brane. Here, \( T\) is the brane tension, with its minimum value being \(T_{\text{min}}=0 \) for AdS/ICFT and \( T_{\text{min}}=-(d-1) \) for AdS/BCFT, where we set the AdS radius \(l=1\).  In AdS/ICFT, the Casimir energy vanishes for transparent interfaces with zero brane tension, making our formula closely resemble (\ref{Dong}). Conversely, in AdS/BCFT, the Casimir energy is typically non-zero, even at zero or minimal tensions. Since the Casimir energy is the renormalized vacuum energy, we renormalize the area using holographic renormalization \cite{deHaro:2000vlm}, which can yield a negative Casimir energy. In fact, one can also renormalize the RT or Dong formulas similarly, yielding the renormalized entanglement or Rényi entropy \cite{Taylor:2016aoi}.

For AdS/ICFT in the probe limit, similar to the RT formula (\ref{RT}), the Casimir energy (\ref{Casimir}) is proportional to the area of a codim-1 minimal surface:
\begin{align}\label{Casimir ICFT}
W_{\text{ICFT}}=T  \frac{\text{Area(Minimal Surface}_1)_{\text{ren}}}{8\pi G_N}+O(T^2).
\end{align} 
This known result~\cite{Bachas:2001vj} validates our more general formula (\ref{Casimir}). The AdS/BCFT case is more interesting. In the minimal-tension limit, we find that the normalized log partition function agrees with that of the normal \( O(N) \) model in the weak-coupling limit:
\begin{align}\label{Casimir BCFT}
\lim_{T\to T_{\text{min}}}\frac{\log Z_{\rm BCFT}}{C_D}=\lim_{\lambda\to 0^+} \frac{\log Z_{\rm O(N)}}{C_D},
\end{align}  
where $C_D$ is the norm of the displacement operator. In these limits, we conjecture that pure-tension AdS/BCFT
is dual to the normal Ising model ($N=1$). For $N>1$, we propose that introducing $N-1$ massless scalars on the EOW
brane may reproduce the tilt sector and extend this duality. We test the duality by comparing Casimir energy and boundary entropy.

\rrr{Area formula} Deriving the area formula (\ref{Casimir}) is straightforward. However, it reveals a remarkable connection between the Casimir effect and quantum entanglement through a unified area formula. Consider the Euclidean gravitational action 
\begin{align}\label{action}
I=&-\frac{1}{16\pi G_N}\sum_{a}\int_{N_a} d^{d+1}x\sqrt{g}(R-2\Lambda) \nonumber\\
&+\frac{1}{8\pi G_N}\int_{Q} d^{d}x\sqrt{h}(T-\sum_{a} K_a)+I_{c},
\end{align}
where \( a = 1, 2 \) for AdS/ICFT or \( a = 1 \) for AdS/BCFT. \( K_a \) represents the trace of the extrinsic curvature, and \( I_c \) includes counterterms on the AdS boundary. The tension \( T \) parameterizes the boundary condition. Varying the vacuum action with respect to $T$ yields
\begin{align}\label{d action}
\delta_{T}I&=\frac{1}{16\pi G_N}\sum_{a}\int_{N_a} d^{d+1}x\sqrt{g}(R^{\mu\nu}-\frac{R-2\Lambda}{2}g^{\mu\nu})\delta_{T}g_{\mu\nu} \nonumber\\
&+\frac{1}{16\pi G_N}\int_{Q} d^{d}x\sqrt{h}\Big(T h^{ij}+\sum_{a} (K_a^{\ ij}-K_ah^{ij})\Big)\delta_{T}h_{ij}\nonumber\\
&-\sum_{a}\int_{M_a} d^{d}x\sqrt{\gamma} \frac{T^{ij}}{2} \delta_{T}\gamma_{ij}-\int_{P}d^{d-1}x\sqrt{\sigma} \frac{\tau^{mn}}{2} \delta_{T}\sigma_{mn}\nonumber\\
&+\frac{1}{8\pi G_N}\int_{Q} d^{d}x\sqrt{h}_{\text{ren}} ~\delta T,
\end{align}
where $T_{ij}$ and $\tau_{mn}$ are the renormalized CFT stress tensors on the AdS bdy $M_a$ and defect $P$. The first three lines of the variation vanish due to the Einstein equations, junction conditions on the brane, and Dirichlet conditions on the AdS bdy: $\delta\gamma_{ij}|_M= \delta \sigma_{mn}|_P=0$. The counterterms on \( P \) depend on the tension \( T \) and contribute to the renormalized brane volume. The variation (\ref{d action}) derives the response of the partition function
\begin{align}\label{d I}
\partial_T I=\frac{1}{8\pi G_N}\int_{Q} d^{d}y\sqrt{h}_{\text{ren}}=\frac{V_{\text{ren}}}{8\pi G_N},
\end{align}
where $I=-\ln Z$, and $V$ denotes the brane volume. For the free energy \( W = I/\beta \), we get 
\begin{align}\label{d W}
\partial_T W=\frac{\text{Area(Casimir Brane})_{\text{ren}}}{8\pi G_N},
\end{align}
where $\text{Area}=V/\beta$ with $\beta$ the Euclidean time period. Integrating this gives the area formula (\ref{Casimir}) for the Casimir free energy. We remark that \( \partial_TW \) behaves like a generalized force with respect to the boundary-condition parameter \(T\), and this force is represented by an area in the bulk. Furthermore, the same method provides an alternative derivation of Dong's formula (\ref{Dong}) for Rényi entropy.

The formula (\ref{d I}) is not just specific to the Casimir effect; it highlights a broader connection between various boundary effects and the codim-1 brane. Taking the log-divergent term for the bare action, we obtain a volume formula for the response of the boundary Weyl anomaly:
\begin{align}\label{Weyl anomaly}
\partial_T \mathcal{A}=\partial_T I_{\ln\epsilon}=\frac{V_{\ln\epsilon}}{8\pi G_N}. 
\end{align}
The bulk Weyl anomaly is independent of the boundary-condition parameter \(T\). By considering the boundary deformations described by \( \delta x = f(y) \), we derive the response of correlation functions of displacement operators
\begin{align}\label{DD}
\partial_T \langle D(y_1)... D(y_n)\rangle_c=\frac{-1}{8\pi G_N}\frac{ \delta^nV_{\text{ren}} }{\delta f_1...\delta f_n}|_{f=0},
\end{align}
where $c$ denotes connected. Integrating (\ref{Weyl anomaly}) and (\ref{DD}) over \(T\) gives holographic formulas for boundary Weyl anomalies and correlation functions of the displacement operator. Applications of (\ref{Weyl anomaly},\ref{DD}) will be discussed in future. 

\rrr{Bubbles} 
As an application of (\ref{d W}), we prove that the gravity dual of a vacuum admits no bubbles that can continuously approach the bubble-free saddle. Consider two types of bubbles that approach a bubble-free saddle of energy \( W_0 \) as the tension \( T \) is reduced to \( T_0 \). The first type is enclosed by a closed thin shell with positive tension, which disappears at \( T_0 = 0 \). The second type is bounded by an EOW brane, whose radius shrinks to zero as \( T \) approaches \( T_0 = -\infty \). 
Varying only the bubble tension while keeping the boundary data fixed, we obtain the energy cost from \eqref{d W}:
\( W_B-W_0=\int_{T_0}^T dT \frac{\text{Area(Bubble})}{8\pi G_N} >0.\)
Since the bubble remains away from the AdS boundary, its area does not require UV subtraction and is strictly positive. Therefore, neither type of bubble can exist in the dominant vacuum saddle. For example, \cite{May:2021xhz} showed that a static positive-tension bubble has higher energy than the bubble-free AdS soliton.

\rrr{Interaction energy} As another application of (\ref{d W}), we derive the interaction energy between two defects at long distances: \( W_{\text{I}}=W(A\cup B)-W(A)-W(B)\). As with the mutual information of HEE, the disconnected minimal surface dominates at long distances in the probe limit of AdS/ICFT, resulting in a vanishing interaction energy. Considering backreaction effects, we obtain a non-zero interaction energy at the subleading order in brane tension
\begin{align}\label{WI}
W_{\text{I}}=-C_T 
   \frac{K_d}{r^{2d-1}}T^2 +O(1/r^{2d}, T^3).
\end{align}
Here, $C_T>0$ is the central charge defined by the two-point function of stress tensors \cite{Osborn:1993cr}, $r$ denotes the distance, and $K_d$ depends on the shapes of the two defects and can be either positive or negative. Refer to the appendix for the expression of $K_d$. For spherical defects with radii $r_A$ and $r_B$, \( K_d \sim (r_A r_B)^{d-1} >0\). Notably, when \( d = 4 \), the force between two spherical defects is \( F_{\text{I}}= -\partial_r W_{\text{I}} \sim -(r_Ar_B)^3/r^8 \), which shares the same sign and power law as the Casimir-Polder force between two atoms \cite{Casimir:1947kzi}.

\rrr{Duality} In AdS/CFT, the weakly coupled Einstein gravity is typically dual to a strongly coupled CFT. Remarkably, we find that the minimal-tension limit of AdS/BCFT~\cite{Takayanagi:2011zk} admits a weak-coupling description by the normal $O(N)$ model \cite{Diehl:1996kd}. For fixed $d>2$ and finite $N$, we consider the classically conformal
theory in a flat Euclidean space
\begin{align}\label{ON model}
 S_M=\int_M d^dx\Big[
 \frac12(\partial\boldsymbol\phi)^2+
 \frac{\lambda}{p}(\boldsymbol\phi^2)^{p/2}\Big],
\end{align}
where $p=2d/(d-2)$ and $\lambda>0$. The normal boundary condition fixes a common ordering direction $\boldsymbol n$~\cite{Diehl:1996kd},
with $\boldsymbol\phi\sim v\boldsymbol n\,s^{-(d-2)/2}$, where $s$ is the distance to the boundary and $v^{4/(d-2)}=d(d-2)/(4\lambda)$. For these boundary data, the classical action is minimized by a field aligned with $\boldsymbol n$. Following the mean-field Yamabe parametrization~\cite{Galvani:2021hyy}, we write the minimizer as $\boldsymbol\phi_*=v\boldsymbol n\,u_*^{-(d-2)/2}$, where $u_*\sim s$ and $u_*$ solves the singular Yamabe equation $1-(\partial u_*)^2+2u_*\Delta u_*/d=0$. Substituting this into \eqref{ON model}, we obtain the renormalized classical action $S_{\rm cl}^{\rm ren}=B_\lambda\mathcal F_{\rm ren}[u_*]$, where $B_\lambda=(d-2)^2v^2/8\propto\lambda^{-(d-2)/2}$ and 
\begin{align}\label{ON F}
 \mathcal F[u]=\int_M d^dx\,u^{-d}\big[(\partial u)^2+1\big].
\end{align}
As $\lambda\to0^+$, the classical saddle dominates the partition function, leading to \(-\log Z_{O(N)}[M]=B_\lambda\mathcal F_{\rm ren}[u_*]+o(B_\lambda).\) 
At fixed $N$, both longitudinal and transverse fluctuations are subleading, as found explicitly in the quartic model near four dimensions~\cite{Giombi:2020rmc,Giombi:2025pxx}.

On the gravity side, we label the tension $T=-(d-1)\sqrt{1-\eta^2}$. As $\eta\to0^+$, the brane approaches the conformal boundary with \( z = \eta u(x)+O(\eta^3) \). And the bulk metric approaches $z^2 ds^2=dz^2+[\delta_{ij}+\eta^{2}(z/\eta)^d\tau_{ij}(x)+O(\eta^4)]dx^idx^j$. Note that $z/\eta\le u(x)+O(\eta^2)$ is finite in bulk. The trace of brane boundary condition reproduces the same Yamabe equation, while its traceless part derives $\tau_{ij}=\frac{2u^{1-d}}{d}\left(\partial_i\partial_j u -\frac{\delta_{ij}}{d}\Delta u\right)$. Expanding the gravitational action (\ref{action}) gives $I_{\rm grav}=A_\eta\mathcal F_{\rm ren}[u_*]+o(A_\eta)$, where \( A_\eta = \frac{(d-1) \eta^{2-d}}{16 \pi G_N} \).  See appendix for details. With matched counterterms and \( A_\eta = B_\lambda \sim \frac{\pi^{d/2}}{2^d(d+1)\Gamma(d/2)}C_D\), we obtain
\begin{align} \label{ON dictionary}
 \lim_{C_D\to \infty}\frac{I_{\rm grav}+\log Z_{\rm O(N)}}{C_D}=0.
\end{align}
This establishes (\ref{Casimir BCFT}) on this saddle branch.
For $N>1$, this matching at fixed $\boldsymbol n$ does not probe the tilt operators associated with local rotations of $\boldsymbol n$.
We conjecture that, in these limits, pure-tension AdS/BCFT is dual to the normal Ising model ($N=1$).
We expect that introducing $N-1$ massless scalars on the EOW brane can reproduce the tilt sector and extend the duality to $O(N)$. For simplicity, we fix $\boldsymbol n$ and leave the study of the tilt sector to future work. 

We test the duality~\eqref{ON dictionary} using the strip and wedge
Casimir effect. For the weakly coupled normal $O(N)$ model with
the same ordering direction on both plates, the strip width is
$L=2u_mJ_d$, where $u_m=u(L/2)$ and
$J_d=\sqrt{\pi}\,\Gamma(1+1/d)/\Gamma(1/2+1/d)$~\cite{Galvani:2021hyy}.
At the midplane, the normal stress is $-B_\lambda/u_m^d$~\cite{PhysRevE.56.1642,RitschelGerwinski1997}.
Comparing with the Casimir pressure $-(d-1)\kappa_1/L^d$ gives
$\kappa_1=B_\lambda(2J_d)^d/(d-1)+o(B_\lambda)$. 
Combining the displacement Ward identity~\cite{Giombi:2020rmc} with the mean-field longitudinal susceptibility~\cite{Sun:2025ihw} gives
$C_D=2B_\lambda c_d+o(B_\lambda)$ with $c_d=(d+1)\Gamma(d)/[\pi^{(d-1)/2}\Gamma((d+1)/2)]$.
Thus, \( \lim_{\lambda\to0^+}\frac{\kappa_1}{C_D} =\frac{(2J_d)^d}{2(d-1)c_d}.\) This agrees with the minimal-tension AdS/BCFT
result~\cite{Miao:2024gcq,Miao:2025utb}, giving $2.1652$ in $d=3$
(tricritical $\phi^6$) and $1.9438$ in $d=4$ ($\phi^4$).
For a wedge in $d=4$, the mean-field Casimir amplitude~\cite{PhysRevE.60.5163}, normalized by $C_D$, also agrees with the minimal-tension result for every opening angle $0<\Omega\leq\pi$~\cite{Miao:2025utb}.

We further test the duality (\ref{ON dictionary}) using universal terms of EE for half-balls (boundary entropy), which are determined by the A-type boundary central charges \cite{Hu:2022ymx}. We denote the Weyl anomaly as \(\langle T^\mu{}_\mu\rangle_{\partial M}=2(-1)^{m+1}a_{\text{bdy}}\,E_{2m}\) with \(d=2m+1\). The holographic \(a_{\text{bdy}}\) is given by \cite{Hu:2022ymx}. Using the above convention, we find that \(\lim_{T\to T_{\text{min}}}a_{\text{bdy}}/C_D = \frac{-\pi^{d-1}}{2(d-2)(d+1)\Gamma(d)}\). The boundary central charge \(a_{\text{bdy}}\) for the normal \(O(N)\) model can be calculated from the free energy of Euclidean balls, yielding the same limit as in AdS/BCFT. See appendix. Let us also comment on various bulk central charges \(c_{\text{bulk}}\). Since  \(c_{\text{bulk}}\) is finite, we have \(c_{\text{bulk}}/C_D \to 0\) in the limit for both AdS/BCFT and the normal \(O(N)\) model. Thus, the limit theory (\ref{ON dictionary}) mainly describes the boundary effect.

\rrr{Saturation bound}  In addition to a conjectured bound on the Casimir effect~\cite{Miao:2024gcq, Miao:2025utb}, the weak-coupling limit of the normal $O(N)$ model also asymptotically saturates a recently proved bound on the Weyl anomaly for 3D BCFTs, given by $b/C_D> -3\pi^2/4$ \cite{Diatlyk:2026xqh}. Here, \( b =12a_{\text{bdy}} \) is the A-type boundary central charge. While \cite{Diatlyk:2026xqh} did not provide examples that saturate this bound, we supply them here. 
Given this evidence, we anticipate that the limit theory in duality (\ref{ON dictionary}) will help in discovering new bounds for BCFTs, one of which will be reported in forthcoming work~\cite{Huang}.

\rrr{Strong subadditivity} We find that, in the minimal-tension limit, the holographic Casimir energy obeys the strong subadditivity (SSA):
\begin{align} \label{SSA}
F(A)+F(B)\ge F(A\cup B)+F(A\cap B),
\end{align}
where $F=-\ln Z$ for Euclidean space, and $F=\beta W$ for static Lorentz spacetime. However, SSA does not hold for general brane tensions. As discussed below (\ref{WI}), the interaction energy between two separated defects may take either sign at quadratic order in the brane tension. This situation is analogous to entanglement and Rényi entropies: while HEE in the zero-tension limit satisfies the SSA, HRE with finite tensions generally does not. 
For AdS/ICFT in the probe limit, the SSA of the Casimir energy follows from the minimal-area formula (\ref{Casimir ICFT}) using the same minimal-area reasoning as for HEE \cite{Headrick:2007km}. In fact, all EE inequalities that arise from minimal-area arguments \cite{Bao:2015bfa,Czech:2023xed} also apply to the static Casimir energy. In the case of AdS/BCFT with minimal tension \(T_{\text{min}} = -(d-1)\), the situation is more complex. Backreaction causes the background to deviate from pure AdS, and the Casimir energy cannot be described simply by minimal area. To demonstrate the SSA in this context, we use the duality (\ref{ON dictionary}) with the $O(N)$ model. Recall that, in the weak-coupling limit, the classical action (\ref{ON F}) dominates the free energy of the normal $O(N)$ model. The Casimir energy can be obtained by minimizing the action (\ref{ON F}) with a Dirichlet boundary condition. This minimization approach shares similarities with that of the RT surface, resulting in the SSA for Casimir energy. Let us show the details below. 

Let $u_M$ minimize the action $\mathcal F_M=\int d^dx (1+(\partial u)^2)u^{-d}$ with $u|_{\partial M}=\delta>0$ , and denote its minimum by
$E_\delta(M)$. Replacing $u$ by $\hat{u}=\max\{u,\delta\}$ lowers the action wherever $u<\delta$. That is because, we have $ \delta^{-d}<(1+(\partial u)^2)u^{-d}$ for $u< \delta$, implying $\mathcal F_M(\hat{u})<\mathcal F_M(u)$. As a result, only $u_M\ge \delta $ can minimize the action.  
Extend $u_A$ and $u_B$ by $\delta$ outside their respective domains. We define
$\widetilde u_U=\max\{u_A,u_B\}$ on $U=A\cup B$ and
$\widetilde u_I=\min\{u_A,u_B\}$ on $I=A\cap B$. These fields are continuous on $U$ and $I$, and satisfy $u=\delta$ on $\partial U$ and $\partial I$, respectively. On $\partial A\cap B$, the minimum equals $\delta$, as required
on $\partial I$, while the maximum joins continuously to $u_B$
in $B\setminus A$. The same argument applies on $\partial B\cap A$.
These trial profiles merely exchange the fields and their gradients
on the overlap, preserving their total action: $\mathcal F_U[\widetilde u_U]+\mathcal F_I[\widetilde u_I]=\mathcal F_A[u_A]+\mathcal F_B[u_B]$. Minimality on $U$ and $I$ thus gives
 \(E_\delta(U)+E_\delta(I) \leq  E_\delta(A)+E_\delta(B).\)  As in the proof of SSA for HEE~\cite{Headrick:2007km}, our SSA holds with a common UV cutoff. For intersecting boundaries, we also remove a shared neighborhood around the intersections from all four regions. Since excision commutes with both union and intersection,
the above variational argument remains valid. Consequently, all local counterterms— including those at the newly formed corners—cancel
pairwise in the SSA combination. Thus, SSA survives renormalization at fixed excision radius. Recall that $F=B_\lambda\mathcal F_{\rm ren}[u_*]+o(B_\lambda)$ with $B_\lambda>0$. Thus, the leading free energy obeys SSA as $\lambda\to0^+$. By using the dictionary \eqref{ON dictionary}, we obtain SSA for holographic Casimir energy in the minimal-tension limit. 

A BCFT is defined within a region \(A\). On the full real-space manifold \(A\cup \bar{A}\), the Casimir energy for an ideally reflecting boundary is given by \(W(A)+W(\bar{A})\) \cite{Bordag:2009zz}. This definition cancels certain divergences for curved boundaries. We note that SSA still holds for the total Casimir energy in the minimal-tension limit; it suffices to add the SSA inequalities for \(A\) and \(\bar{A}\). 

Similar to mutual information \cite{Headrick:2010zt}, SSA yields a non-positive interaction energy and inclusion monotonicity for two separated regions. Specifically, we have \( W_{\text{I}}(A',B') \leq W_{\text{I}}(A,B) \leq 0 \) for \(A \subseteq A'\), \(B \subseteq B'\), and \(A' \cap B' = \varnothing\). These regions are enclosed by interfaces or boundaries. Consider a star-shaped region $A_i$ that includes a point $a_i$ from which every other point can be reached by a straight line lying entirely within the region. For $0<s<1$, we have \(A_i^{(s)}=a_i+s(A_i-a_i)\subseteq A_i \), which yields $W_{\text{I}}^{(s)}(r)\geq W_{\text{I}}(r)$ by virtue of inclusion monotonicity. Here $r=|a_2-a_1|$ is the distance between the two regions. Scaling invariance then gives
\(W_{\text{I}}(r/s)=sW_{\text{I}}^{(s)}(r)\ge s W_{\text{I}}(r)\). By taking the derivative with respect to \(s\) and setting \(s \to 1^-\), we derive
\begin{align} \label{force}
F_{\text{I}}=-\partial_r W_{\text{I}}\le \frac{W_{\text{I}}}{r}\le 0.
\end{align}
Thus, SSA results in an attractive Casimir force for star-shaped regions enclosed by defects, not limited to reflection-symmetric cases \cite{Kenneth:2006vr,Bachas:2006ti,Diatlyk:2024qpr}.

\rrr{Conclusions} This letter derives an area formula for the holographic Casimir energy, unifying quantum entanglement and the Casimir effect in a geometric framework in AdS/CFT. Furthermore, we prove that the minimal-tension AdS/BCFT and the weak-coupling limit of the normal $O(N)$ model have
identical normalized log partition functions. Both theories asymptotically saturate several BCFT bounds and guide the discovery of new ones. Our applications include the suppression of vacuum bubbles, a Casimir-Polder-like force between distant defects, and SSA of the holographic Casimir energy in the minimal-tension limit. This yields an attraction theorem for star-shaped bodies beyond the reflection-symmetric case. It is interesting to test further the proposed duality between the limiting theories of AdS/BCFT and the normal Ising model, as well as to extend this duality to the normal \(O(N)\) model by introducing \(N-1\) massless brane scalars. A nontrivial test would involve matching mixed correlators of the tilt and displacement operators. Finally, in the minimal-tension limit, the EOW brane becomes flat, suggesting a potential connection between flat-space holography and the weakly coupled normal \(O(N)\) model.

\section*{Acknowledgements}
This work is supported by the NSFC (No.12675083). 
This work is performed with the assistance of AI. The author takes full responsibility for the scientific content.

\appendix

\section{Interaction energy}

This appendix derives the interaction energy $W_{\text{I}}=W(A\cup B)-W(A)-W(B)$ of two distant static defects at quadratic order in brane tension in AdS/ICFT. As in the calculation of holographic mutual R\'enyi information~\cite{Dong:2016fnf}, the Casimir area formula ~(\ref{d W})
gives
\begin{equation}
  8\pi G_N\,\partial_T W_{\text{I}}
  =\Delta_B\mathcal A_A+\Delta_A\mathcal A_B ,
\end{equation}
where \( \Delta_B \mathcal{A}_A \) represents the change in the area of brane \( A \) when brane \( B \) is added at the same tension. At linear order in \( T \), each area change is obtained by contracting the two brane sources with the graviton Green's function. The symmetry under the interchange of the sources implies that \( \Delta_B \mathcal{A}_A^{(1)} = \Delta_A \mathcal{A}_B^{(1)} \). Thus, integrating from \( 0 \) to \( T \) yields:
\begin{equation}\label{app A: WI}
 W_{\text{I}}=\frac{T}{16\pi G_N}
     \int_{Q_A^0}d^{d-1}x\,\sqrt{h}\,
       h^{\mu\nu}\delta h^B_{\mu\nu}+O(T^3).
\end{equation}
Here, \( Q_A^0 \) denotes the spatial section of the unperturbed brane, and \( h^{\mu\nu} = g^{\mu\nu} - N^{\mu} N^{\nu} \) projects onto the full Euclidean brane. The metric perturbation \( \delta h^B_{\mu\nu} \) is linear in \( T \). Since \( Q_A^0 \) is an extremal surface, the change in its location does not contribute to the first-order area variation.

Since the distance \( r \) is much larger than the size of branes, we have \( z/r \ll 1 \) on \( Q_A^0 \). In the Fefferman--Graham gauge, the metric perturbation is given by $\delta h^B_{ij}=(16\pi G_N/d)z^{d-2}\langle T^B_{ij}\rangle+\cdots$ \cite{deHaro:2000vlm}. Note that \( \delta h^B_{z\mu}  = 0 \), where \( \mu = (z,i) \). The stress tensor is traceless away from brane \( B \). Therefore, at leading order for large \( r \) and \( O(T^2) \), (\ref{app A: WI}) simplifies to:
\begin{equation}\label{app A: shape}
 \begin{aligned}
  W_{\text{I}}^{(2)} &\simeq -\frac{T}{d}\,M_A^{ij}
                      \langle T^B_{ij}(\mathbf x_A)\rangle ,\\
  M_X^{ij} &=\int_{Q_X^0}d^{d-1}x\,\sqrt{h_0}\,
                       N_0^iN_0^j. \end{aligned}
\end{equation}
Here, \( X = A, B \) and \( \mathbf x_X \) represents a reference point in \( X \). In the flat metric \( dz^2 + d\mathbf x^2 \), we have \( \sqrt{h_0} = z^d \sqrt{h} \), \( N_0^i =N^i/z \) and $N_0^{\tau}=0$. 

For a static metric perturbation supported near \(\mathbf{x}_A\), the same area variation applied to brane \(B\) leads to, to first order in \(T\):
\begin{align}
 \delta_q W_B
 &=\frac{T}{8\pi G_N}\,\delta_q\mathcal A_B^0
 \simeq -\frac{T}{d}M_B^{kl}
             \delta_q\langle T_{kl}(\mathbf x_B)\rangle_0
 \nonumber\\
 &\simeq \frac{T}{2d}M_B^{kl}
          \int d\tau\,d^{d-1}x_A\,\delta g_{(0)}^{ij}(\mathbf x_A)
 \nonumber\\[-2pt]
 &\hspace{1.4cm}\times
   \langle T_{ij}(\tau,\mathbf x_A) T_{kl}(0,\mathbf x_B)\rangle_0.
 \label{app A: d WB}
\end{align}
Comparing with $\delta_q W_B=\frac{1}{2}\int d^{d-1}x_A\,\delta g_{(0)}^{ij}(\mathbf x_A)
\langle T^B_{ij}(\mathbf x_A)\rangle$ gives
\begin{equation}\label{app A: stress}
 \langle T^B_{ij}(\mathbf x_A)\rangle
 \simeq \frac{T}{d}M_B^{kl}\int d\tau\,
             \langle T_{ij}(x)T_{kl}(0)\rangle_0 ,
\end{equation}
where $x=(\tau,r\mathbf n)$, $r\mathbf n=\mathbf x_A-\mathbf x_B$. The vacuum stress-tensor two-point function is given by~\cite{Osborn:1993cr},
\begin{equation}\label{app A: TT}
 \begin{aligned}
 \langle T_{ij}(x)T_{kl}(0)\rangle_0=\frac{C_T}{x^{2d}}\,\mathcal I_{ij,kl}(x),
 \end{aligned}
\end{equation}
where \( \mathcal I_{ij,kl}(x)=\tfrac12(I_{ik}I_{jl}+I_{il}I_{jk})-\tfrac1d\delta_{ij}\delta_{kl}\), $I_{ij}=\delta_{ij}-2x_i x_j/x^2$ and $x^2=\tau^2+r^2$.
By substituting (\ref{app A: stress}, \ref{app A: TT}) into (\ref{app A: shape}) and performing the tensor contractions and the time integral, we obtain
\begin{equation}\label{app A: far energy}
 W_{\text{I}}^{(2)}
 =-\frac{C_T T^2\sqrt{\pi}\,\Gamma(d-\tfrac12)}
         {d^2\Gamma(d)}
   \frac{\mathcal K_d}{r^{2d-1}}+O(r^{-2d}),
\end{equation}
with 
\begin{align}
 \mathcal K_d={}&\operatorname{tr}(M_A M_B)
 -\frac{\operatorname{tr}(M_A)\operatorname{tr}(M_B)}{d}
 \nonumber\\
 &-\frac{2(2d-1)}{d}\,\mathbf b_A\cdot\mathbf b_B
 +\frac{4d^2-1}{d(d+1)}\,m_A m_B ,
 \label{app A: orientation}
\end{align}
where $\mathbf b_X=M_X\cdot \mathbf n$, $m_X=\mathbf n\cdot\mathbf b_X$ and \( K_d=\frac{\sqrt{\pi}\,\Gamma\left(d-\frac{1}{2}\right)}{d^2\Gamma(d)}\,\mathcal{K}_d\) in (\ref{WI}).  Note that $\mathcal K_d$ can have either sign, depending on the
shapes and their relative orientation. For two thin, finite plates with unit normals \(\mathbf{e}_X\), approximate translational invariance along each plate leads to \(M_X^{ij} \simeq c_X e_X^i e_X^j\) with \(c_X > 0\). For $\mathbf e_A\perp\mathbf n$, we get $\mathcal K_d\simeq c_Ac_B[(\mathbf e_A\cdot\mathbf e_B)^2-1/d]$, which is positive for parallel plates and negative for perpendicular ones. For two balls of radii $r_A$ and $r_B$, we have \(M_X=a_d r_X^{d-1} \bf{I}\) and \(\mathcal K_d=\frac{d-2}{d+1}\,a_d^2(r_A r_B)^{d-1}\). Numerical calculations yield \(a_4\simeq 3.0284\) and $\mathcal K_4\simeq3.6685(r_A r_B)^3$.

\section{Gravitational reduction for $O(N)$ duality }\label{app:gravity}

This appendix derives the gravitational effective action in the minimal-tension limit. 
As \( \eta \to 0^+ \) for the tension \( T = -(d-1)\sqrt{1-\eta^2} \), the brane approaches the AdS boundary \( z = Z(x) = \eta u(x) + O(\eta^3) \). In the Fefferman–Graham gauge, the bulk metric approaches 
\begin{equation}
\begin{aligned}
 ds^2&=\frac{dz^2+g_{ij}dx^idx^j}{z^2},\\
 g_{ij}&=\delta_{ij}
 +\eta^{2}(\frac{z}{\eta})^d\tau_{ij}(x)+O(\eta^4),
\end{aligned}
\end{equation}
where \( z/\eta \le u(x) + O(\eta^2) \) is finite, and the bulk region is within \( 0 \le z \le Z(x) \). We have $\tau^i{}_i=0$ and $\partial^i\tau_{ij}=0$ from Einstein equations. The Neumann boundary condition for the EOW brane is $K^i{}_j=T\delta^i{}_j/(d-1)$. The trace and traceless
parts at order $O(\eta^2)$ yield, respectively,
\begin{equation}\label{grav:brane}
 \begin{aligned}
 &1-(\partial u)^2+\frac{2u}{d}\Delta u=0,\\
 &\tau_{ij}
 =\frac{2u^{1-d}}{d}
 \left(\partial_i\partial_j u
 -\frac{\delta_{ij}}{d}\Delta u\right).
\end{aligned}
\end{equation}
The second expression is conserved by the first equation, which is consistent with the constraints \( \tau^i{}_i = 0 \) and \( \partial^i \tau_{ij} = 0 \). 

The traceless condition \(\tau^i{}_i = 0\) eliminates linear metric corrections from the brane volume elements and extrinsic curvatures. As a result, we have $\sqrt h=Z^{-d}[1+\frac12(\partial Z)^2+\cdots]$ and $K=-d+\frac d2(\partial Z)^2-Z\Delta Z+\cdots$.
Given that \(R = -d(d + 1)\), the UV-subtracted bulk contribution is given by $-\int_M d^dx\,Z^{-d}/(8\pi G_N)$. Combining the bulk and brane actions results in
\begin{align}\label{ON grav reduction}
 I_{\text{ grav}}
 ={}&\frac{1}{8\pi G_N}
 \Big[\int_M d^dx\,Z^{-d}\Big(T+d-1
 \nonumber\\
 &\qquad+\frac T2(\partial Z)^2+Z\Delta Z\Big)
 \Big]_{\text{ ren}}+o(A_\eta).
\end{align}
By integrating by parts for the term \(Z\Delta Z\), the coefficient of \((\partial Z)^2\) changes to \(T/2 + d - 1\). Using the expansion \(Z = \eta u + O(\eta^3)\) and noting that \(T + d - 1 = (d - 1)\eta^2/2 + O(\eta^4)\), we ultimately obtain 
\begin{align}\label{ON grav result}
 I_{\text{grav}}
 =A_\eta\mathcal F_{\text{ ren}}[u_*]+o(A_\eta),\ A_\eta=\frac{(d-1)\eta^{2-d}}{16\pi G_N},
\end{align}
with $\mathcal F$ defined in \eqref{ON F}.
The integration-by-parts boundary terms are kept and combined with the counterterm \(I_c\) on the boundary \(\partial M\), leading to a finite renormalized action.

\section{Boundary central charges of $O(N)$ model}\label{app:ON charges}

This appendix derives boundary central charges for the normal $O(N)$ model in the weak-coupling limit. 

\rrr{Displacement operator} Consider a slightly deformed half-space $x\ge f(\mathbf y)$, which corresponds to $x=u+\xi(u,\mathbf y)$ with $\xi(0,\mathbf y)=f(\mathbf y)$. Then the action (\ref{ON F}) becomes
\begin{align}
I=B_{\lambda}\int\frac{du\,d^{d-1}y}{u^d}
 \left[2+\frac{(\partial\xi)^2}{1+\partial_u\xi}\right].
\end{align}
From the linearized equation $\partial^2\xi-(d/u)\partial_u\xi=0$ and boundary condition $\xi(0,\mathbf y)=f(\mathbf y)$, we solve the solution
\begin{align}
 \xi(u,\mathbf y)
 =\frac{c_d}{d+1}\int d^{d-1}y'\,
 \frac{u^{d+1}f(\mathbf y')}
 {(u^2+|\mathbf y-\mathbf y'|^2)^d},
\end{align}
where $c_d=(d+1)\Gamma(d)/
[\pi^{(d-1)/2}\Gamma((d+1)/2)]$.
Integrating by parts and using the equation of motion, we obtain the quadratic
on-shell action
\begin{align}
I^{(2)}
 &=-B_{\lambda}\int_{u=\epsilon}d^{d-1}y\,
 u^{-d}\xi\partial_u\xi\nonumber\\
 &=-B_{\lambda}c_d\int d^{d-1}y\,d^{d-1}y'\,
 \frac{f(\mathbf y)f(\mathbf y')}
 {|\mathbf y-\mathbf y'|^{2d}},
\end{align}
where we have omitted local contact terms. Comparing with
\begin{align}
 \left.\frac{\delta^2\log Z}
 {\delta f(\mathbf y)\delta f(\mathbf 0)}\right|_{f=0}
 =\langle D(\mathbf y)D(\mathbf 0)\rangle
 =\frac{C_D}{|\mathbf y|^{2d}},
\end{align}
we get the B-type boundary central charge 
\begin{align}\label{ON CD}
 C_D=2B_\lambda c_d+o(B_\lambda).
\end{align}

\rrr{A-type charge} Consider a Euclidean ball of radius $R$ in $d=2m+1$
dimensions. The singular Yamabe equation has an
exact solution $u_*=(R^2-r^2)/(2R)$. By introducing a UV
cutoff $r=R-\epsilon$ and changing variables to
$x=u_*/r$, we find
\begin{align}
I_\epsilon[u_*]
 &=B_\lambda \Omega_{d-1}\int_0^{R-\epsilon}dr\,
 \frac{r^{d-1}}{u_*^d}
 \left(1+\frac{r^2}{R^2}\right)\nonumber\\
 &=2B_\lambda\Omega_{d-1}\int_{x_\epsilon}^{\infty}dx\,
 \frac{\sqrt{1+x^2}-x}{x^d},
\end{align}
where $\Omega_{d-1}=2\pi^{d/2}/\Gamma(d/2)$ and
$x_\epsilon\simeq\epsilon/R$. The $x^{2m}$ term in
the expansion of $\sqrt{1+x^2}$ gives the logarithmic
divergence
\begin{align}
 \left.I_\epsilon[u_*]\right|_{\log}
 &=2B_\lambda\Omega_{2m}\binom{1/2}{m}\log\frac R\epsilon
 \nonumber\\
 &=\frac{4(-1)^{m+1}\pi^m}{(d-2)m!}B_\lambda
 \log\frac R\epsilon.
\end{align}
Since the traceless extrinsic curvature vanishes on
the sphere, only the A-type anomaly contributes.
Comparing with 
\begin{align}
 \left.(-\log Z)\right|_{\log}
 =4(-1)^m a_{\rm bdy}\log\frac R\epsilon,
\end{align}
we get
\begin{align}\label{ON abdy}
 a_{\rm bdy}
 =-\frac{\pi^{(d-1)/2}B_\lambda}
 {(d-2)\Gamma((d+1)/2)}+o(B_\lambda).
\end{align}
Combining \eqref{ON CD} and \eqref{ON abdy}, we finally obtain
\begin{align}
 \lim_{\lambda\to0^+}\frac{a_{\rm bdy}}{C_D}
 =-\frac{\pi^{d-1}}{2(d-2)(d+1)\Gamma(d)},
\end{align}
which agrees with the minimal-tension limit of AdS/BCFT.


\begin{thebibliography}{00}

\bibitem{Gaiotto:2014kfa}
D.~Gaiotto, A.~Kapustin, N.~Seiberg and B.~Willett,
JHEP \textbf{02}, 172 (2015)

\bibitem{Chang:2018iay}
C.~M.~Chang, Y.~H.~Lin, S.~H.~Shao, Y.~Wang and X.~Yin,
JHEP \textbf{01}, 026 (2019)

\bibitem{Casimir:1948dh}
H.~B.~G.~Casimir,
Indag. Math. \textbf{10}, no.4, 261-263 (1948)


\bibitem{Bordag:2009zz}
M.~Bordag, G.~L.~Klimchitskaya, U.~Mohideen and V.~M.~Mostepanenko,
Int. Ser. Monogr. Phys. \textbf{145}, 1-768 (2009)
Oxford University Press, 2009

\bibitem{Maldacena:1997re}
  J.~M.~Maldacena,
  Int.\ J.\ Theor.\ Phys.\  {\bf 38}, 1113 (1999)
  [Adv.\ Theor.\ Math.\ Phys.\  {\bf 2}, 231 (1998)]

\bibitem{Ryu:2006bv}
S.~Ryu and T.~Takayanagi,
Phys. Rev. Lett. \textbf{96}, 181602 (2006)

\bibitem{Dong:2016fnf}
X.~Dong,
Nature Commun. \textbf{7}, 12472 (2016)

\bibitem{Hung:2011nu}
L.~Y.~Hung, R.~C.~Myers, M.~Smolkin and A.~Yale,
JHEP \textbf{12}, 047 (2011)

\bibitem{Bachas:2001vj}
C.~Bachas, J.~de Boer, R.~Dijkgraaf and H.~Ooguri,
JHEP \textbf{06}, 027 (2002)

\bibitem{Takayanagi:2011zk}
  T.~Takayanagi,
  Phys.\ Rev.\ Lett.\  {\bf 107} (2011) 101602
  
\bibitem{deHaro:2000vlm}
S.~de Haro, S.~N.~Solodukhin and K.~Skenderis,
Commun. Math. Phys. \textbf{217}, 595-622 (2001)

\bibitem{Taylor:2016aoi}
M.~Taylor and W.~Woodhead,
JHEP \textbf{08}, 165 (2016)


\bibitem{May:2021xhz}
A.~May, P.~Simidzija and M.~Van Raamsdonk,
JHEP \textbf{08}, 037 (2021)

\bibitem{Osborn:1993cr}
H.~Osborn and A.~C.~Petkou,
Annals Phys. \textbf{231}, 311-362 (1994)

\bibitem{Casimir:1947kzi}
H.~B.~G.~Casimir and D.~Polder,
Phys. Rev. \textbf{73}, 360-372 (1948)



\bibitem{Diehl:1996kd}
H.~W.~Diehl,
Int. J. Mod. Phys. B \textbf{11}, 3503-3523 (1997)


\bibitem{Galvani:2021hyy}
A.~Galvani, G.~Gori and A.~Trombettoni,
Phys. Rev. E \textbf{104}, no.2, 024138 (2021)

\bibitem{Giombi:2020rmc}
S.~Giombi and H.~Khanchandani,
JHEP \textbf{11}, 118 (2020)

\bibitem{Giombi:2025pxx}
S.~Giombi and Z.~Sun,
JHEP \textbf{12}, 011 (2025)



\bibitem{PhysRevE.56.1642}
M.~Krech,
Phys. Rev. E \textbf{56}, no.2, 1642--1659 (1997)

\bibitem{RitschelGerwinski1997}
U.~Ritschel and M.~Gerwinski,
Physica A \textbf{243}, no.3-4, 362--376 (1997)


\bibitem{Sun:2025ihw}
X.~Sun and S.~K.~Jian,
SciPost Phys. \textbf{18}, no.6, 210 (2025)

\bibitem{Miao:2024gcq}
R.~X.~Miao,
Phys. Rev. D \textbf{112}, no.8, L081901 (2025)

\bibitem{Miao:2025utb}
R.~X.~Miao,
JHEP \textbf{04}, 023 (2025)

\bibitem{PhysRevE.60.5163}
A.~Hanke, M.~Krech, F.~Schlesener and S.~Dietrich,
Phys. Rev. E \textbf{60}, 5163--5174 (1999)


\bibitem{Hu:2022ymx}
Q.~L.~Hu, D.~Li, R.~X.~Miao and Y.~Q.~Zeng,
JHEP \textbf{09}, 037 (2022)


\bibitem{Diatlyk:2026xqh}
O.~Diatlyk, Z.~Sun and Y.~Wang,
[arXiv:2611.08476 [hep-th]].


\bibitem{Huang}
Z.~R.~Huang, and R.~X.~Miao, in preparation.

\bibitem{Headrick:2007km}
M.~Headrick and T.~Takayanagi,
Phys. Rev. D \textbf{76}, 106013 (2007)

\bibitem{Bao:2015bfa}
N.~Bao, S.~Nezami, H.~Ooguri, B.~Stoica, J.~Sully and M.~Walter,
JHEP \textbf{09}, 130 (2015)

\bibitem{Czech:2023xed}
B.~Czech, S.~Shuai, Y.~Wang and D.~Zhang,
Phys. Rev. D \textbf{109}, no.10, L101903 (2024)

\bibitem{Headrick:2010zt}
M.~Headrick,
Phys. Rev. D \textbf{82}, 126010 (2010)

\bibitem{Kenneth:2006vr}
O.~Kenneth and I.~Klich,
Phys. Rev. Lett. \textbf{97}, 160401 (2006)

\bibitem{Bachas:2006ti}
C.~P.~Bachas,
J. Phys. A \textbf{40}, 9089-9096 (2007)

\bibitem{Diatlyk:2024qpr}
O.~Diatlyk, H.~Khanchandani, F.~K.~Popov and Y.~Wang,
Phys. Rev. Lett. \textbf{133}, no.26, 261601 (2024)


 
\end{thebibliography}
\end{document}